# Near-field current cancellation signature of curve topology in space-filling patch antennas: A Lebesgue-Hilbert comparison

Tana John Tara[1,#], Abhijeet Das[2,#], Sanjeev Kumar[1,*]

[1]Center for Advanced Research, Department of Physics, Rajiv Gandhi University, Rono Hills, Doimukh, Arunachal Pradesh – 791112, India

[2]Department of Bioengineering, Indian Institute of Science, Bengaluru, Karnataka – 560012, India

[#]Equal contribution

[*]Corresponding Authors: sanjeev.kumar@rgu.ac.in

**Abstract:** Fractal-like space-filling curves are widely used to design compact, multiband patch antennas; however, nearly all reported designs employ approximately space-Filling, self-Avoiding, Simple, Self-similar (FASS) curves, leaving the significance of the curve’s topology unexplored. Here, we studied the space-filling curve topology by comparing a non-FASS Lebesgue patch, violating self-similarity, against the self-similar Hilbert patch from first to third order, at matched electrical size solved by the method of moments on a fixed lossy FR4 substrate. The topologies were observed to be interchangeable against the fundamental limits, with both resonating above the McLean small-antenna Q-bound and sharing a single radiation efficiency envelope governed by electrical size and dielectric loss, highlighting that relaxing self-similarity yields no advantage for miniaturization or efficiency. A metric, defined for quantifying the antiparallel current cancellation over the radiating conductor, was able to distinguish between the topologies at third order and is a near-field descriptor of the space-filling curve-facilitated reorganization of current decoupled from gain and efficiency. The designed fixed aperture supports dense multiband coverage, holding promise for near-field sensing. This work shows that the curve's self-similar topology confers no radiative advantage; therefore, the choice of curve should follow from the target resonance bands for specific application.

**Introduction:** Compact or miniaturized antennas are in increasing demand to operate efficiently across wide and/or broad frequency ranges while improving radiation performance [1]. Herein, owing to their planar structure, low profile, and easy fabrication on low-cost substrates like FR4, microstrip patch antennas are among the most utilized radiators [2-3]. Moreover, fractal-like geometries have been greatly investigated due to their ability to provide multi-resonant bands and miniaturized design following their self-similar and space-filling properties [4-5], resulting in wideband and/or multiband antennas with acceptable radiation properties [6-7]. Nevertheless, electrically small antennas $(ka < 1)$ are bounded by fundamental limits, i.e., as the electrical size $(ka)$ decreases, the radiation resonant quality factor $(Q)$ rises steeply, constraining the bandwidth [8], while a complementary limit caps the radiation efficiency attainable at a given size and conductor conductivity [9-10]. Here, $k = \frac{2\pi}{\lambda}$ being the free-space wavenumber and $a$ being the radius of the smallest sphere circumscribing the antenna. For planar microstrip patches, the free-space or Chu bound is orders of magnitude loose, i.e., a geometry-appropriate bound instead scales as $\left(\frac{\lambda_\varepsilon}{l_x}\right)^5$, where $\lambda_\varepsilon = \frac{\lambda}{\sqrt{\varepsilon_r}}$ is the wavelength in the substrate and $l_x$ is the resonant length of the patch along the radiating direction, and conventional patch shapes operate near-optimally in bandwidth [11]. In this context, fractal-like space-filling curves are a widely used approach for designing compact, multiband radiating elements [4, 7], based on the rationale that folding an electrically long conductor lowers the resonant frequency.

The advantage of successive iterations for fractal-like patches saturates beyond a few orders, with $Q$ and ohmic loss rising and efficiency falling [12]. Fundamentally, in patch, as opposed to wire, geometries, the resonance is governed by the outer aperture dimension rather than the unfolded path length, making space-filling miniaturization less applicable to the patch configuration [12]. A unifying electrodynamic context instead attributes the degree of miniaturization to the geometric path length and different electromagnetic responses of space-filling curves to the topology of their current distribution [13]. Space-filling curves of comparable compactness can thus differ markedly (Peano vs. Hilbert), e.g., exhibit distinct cross polarization and distinct metamaterial behaviour, traced to the symmetry of the induced current [13].

The topological view exposes a variable, i.e., self-similarity, largely unexamined in the existing literature. Nearly all space-filling patch elements employ FASS (approximately space-Filling, self-Avoiding, Simple, Self-similar) curves, of which the Hilbert curve is canonical with exact self-similarity. Because every space-filling curve has a fractal dimension of 2 [14, 15], the same as the topological dimension, dimension cannot distinguish one curve from another. Subsequently, the discriminating feature should possibly be topological, like self-similarity, self-avoidance, and fold connectivity [13, 15]. In this regard, the Lebesgue (Z-order, or Morton) curve is a counterexample violating self-similarity [14] by traversing diagonal sub-square paths joined by straight segments. Nevertheless, whether relaxing self-similar space-filling curves’ topology changes the radiating current in a systematic, measurable manner has not been established in the literature.

In this work, we isolate the topological variable by comparing non-FASS Lebesgue and FASS Hilbert microstrip patches at matched iteration order and matched $ka$, using the method of moments solver. We evaluate the comparison on two axes. First, against the fundamental limits where both topologies resonate well above the small antenna $Q$-bound [16] and collapse onto a single radiation efficiency $(\eta)$ vs. $ka$ envelope, implying that violation of self-similarity confers no miniaturization or efficiency advantage. Second, we introduce a current coherence metric that quantifies antiparallel-current cancellation over the radiating conductor. We observed that the metric distinguishes between the topologies at higher orders (3rd-order), where every Lebesgue_O3 (3rd-order Lebesgue curve) band achieves near-complete cancellation, whereas the Hilbert_O3 bands are weaker and more scattered. The signature emerges only as fold density increases and is interpreted as a near-field signature of current reorganization, decoupled from radiation performance.

**Methods:** The studied antennas are analysed by the method of moments using the MATLAB Antenna Toolbox [17-18] in MATLAB 2026b. Each patch is a $38 \times 38 \; mm^2$ connected metal trace on an FR4 substrate $(\varepsilon_r = 4.4, tan\delta = 0.02)$ with thickness $h = 1.6 \; mm$. The ground plane dimension coincides with that of the substrate, and the conductor is modelled as a perfect electric conductor (PEC), so that the dielectric substrate accounts for the only signal loss. Each patch is excited by a coaxial probe feed from the ground plane, and their position is optimized per order for the Lebesgue patch geometry by a two-stage parametric sweep. The S-parameter is swept over 1-5 *GHz* (401 points); resonant bands are identified by $|S_{11}| < -10 \; dB$ and the input impedance is obtained from the bilinear transform $Z_{in} = Z_0 \left( \frac{1+S_{11}}{1-S_{11}} \right)$.

**Results and Discussion:** The per-band reflection coefficient and input impedance are shown in Fig. S1 for the Lebesgue patch geometry O1-O3 (Fig. 1(a-c)) and Fig. S2 for the Hilbert patch geometry O1-O3 (Fig. 1(d-f)). At each resonance, we extract the peak and boresight gain, $\eta$, and $Q$ using the impedance-derivative method [19], $Q(\omega_0) = \left(\frac{\omega_0}{2R}\right)\sqrt{R'^2 + \left(X' + \frac{|X|}{\omega_0}\right)^2}$, with $Z_{in} = R + jX$ and primes denoting $\frac{d}{d\omega}$ at the resonant frequency $\omega_0$. The electrical size is $ka = \frac{2\pi f a}{c}$ with $a = \sqrt{2} \times 19 = 26.87\ mm$, the radius of the smallest sphere enclosing the complete antenna, benchmarked against the McLean bound[16] $\frac{1}{(ka)^3} + \frac{1}{ka}$. The current distribution topology is quantified over the top conductor (ground plane excluded) by the coherence ratio $C = \frac{|\int J_s dA|}{\int |J_s| dA}$, with $|\int J_s dA| = \sqrt{|\int J_x dA|^2 + \left|\int J_y dA\right|^2}$ and with $J_s\ (A/m)$ being the surface current density and $dA\ (m^2)$ is the differential element of conductor area, evaluated at each resonance from the complex phasor surface current density on the discrete mesh over triangular facets of area. The numerator is the net in-plane current moment, proportional to the broadside $\theta = 0^\circ$ radiated amplitude, and the denominator is the total unsigned current of the conductor, so $C \in [0,1]$ is the fraction of the current surviving the phasor vector sum, and $\Phi = 1 - \mathrm{C}$ is the fraction lost to antiparallel cancellation, termed the cancellation fraction. Because $C$ neglects the propagation phase factor over the full radiation integral, it is a near-field descriptor of current organization. The dielectric lossless simulations $(tan\delta = 0.0)$ isolated the dielectric contribution to efficiency.

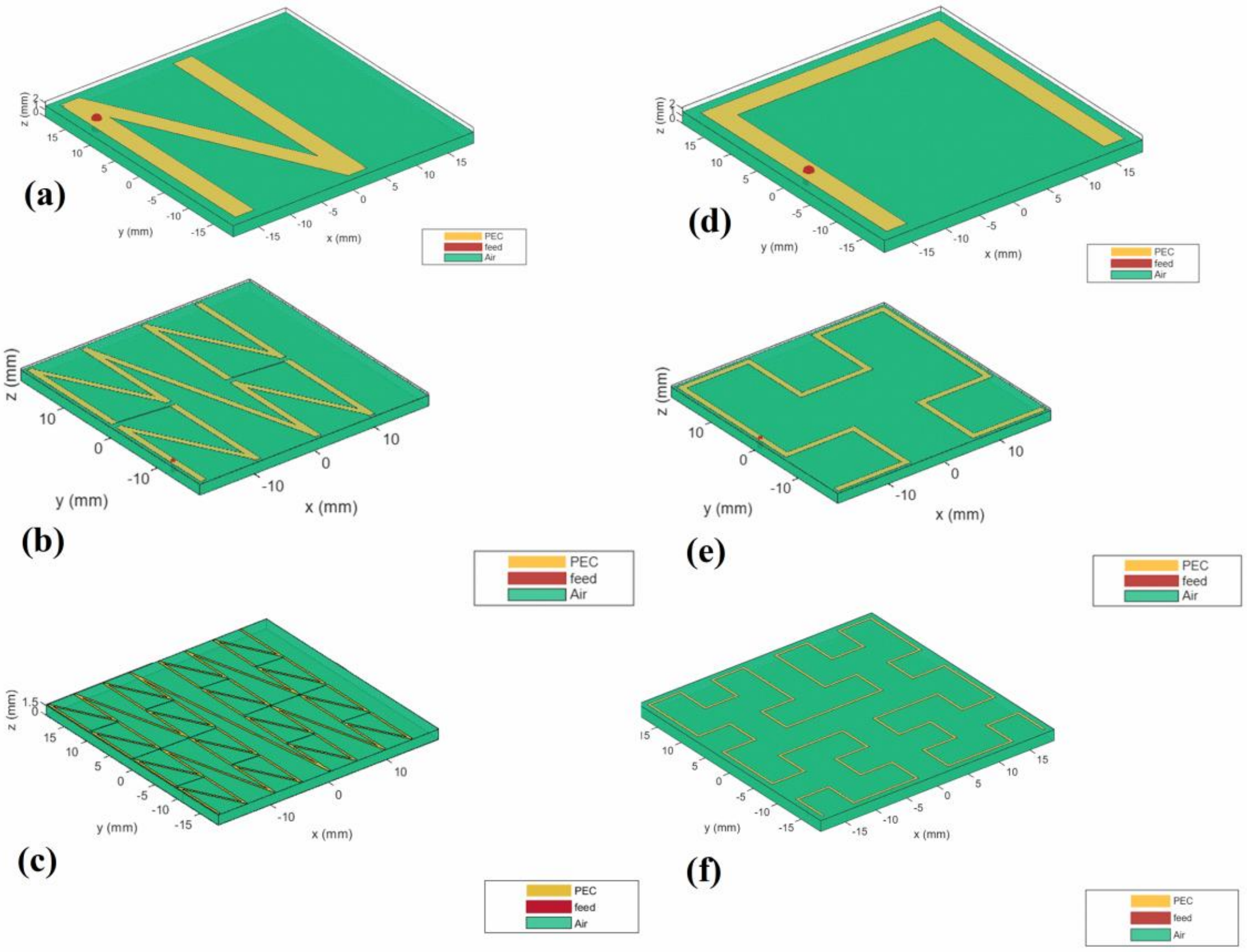

**Fig. 1** Connected-trace realization of the **(a-c)** Lebesgue_O1-O3 and **(d-f)** Hilbert_O1-O3 curves, each patterned as a PEC on FR4 substrate with a coextensive ground plane and a coaxial probe feed.

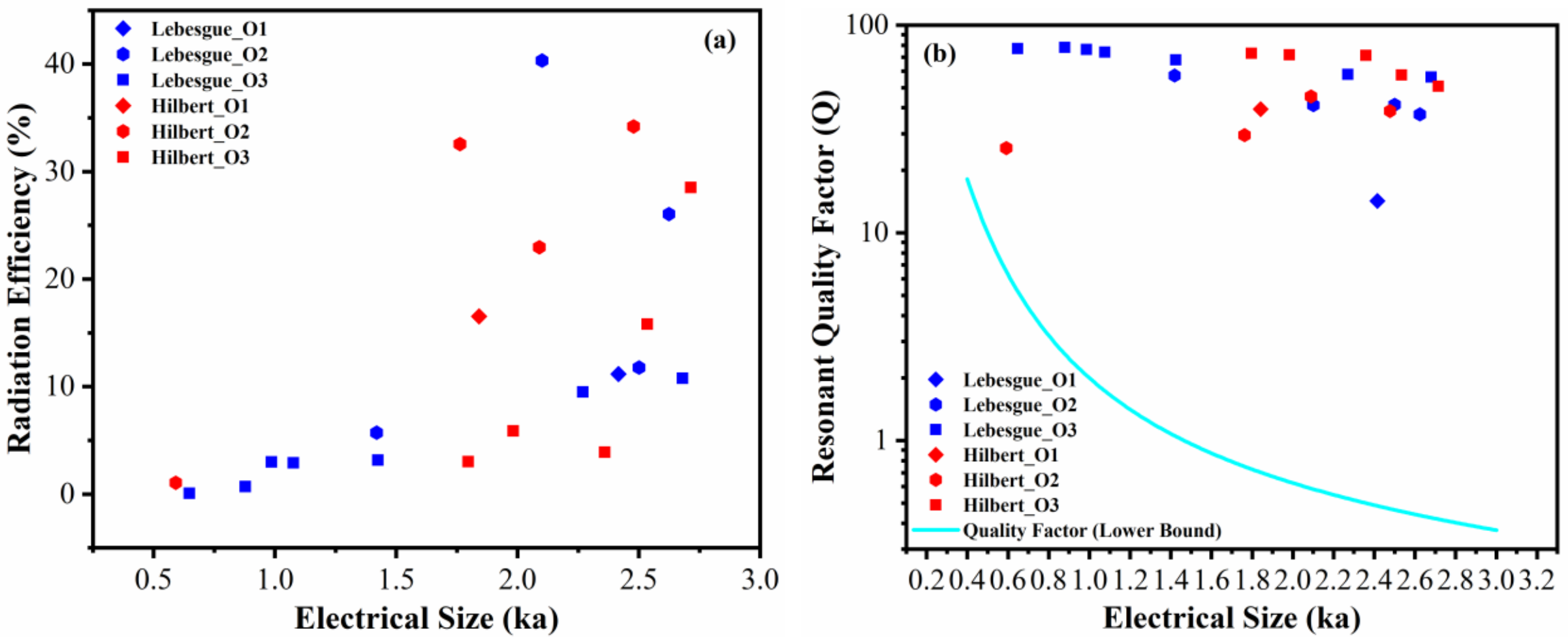

**Fig. 2** Radiation performance of the Lebesgue and Hilbert patches as a function of electrical size. **(a)** Variation of radiation efficiency where the two topologies scatter about an envelope, with neither systematically more efficient at matched electrical size, and **(b)** Variation of quality factor where every resonance lies above the free-space McLean bound (solid line). Blue filled markers and red markers represent the Lebesgue and Hilbert patches, respectively.

Figure 2 exhibits the variation in the $\eta$ and $Q$ parameters for both the patch geometries, and places the antennas firmly in the conventional small-antenna regime, well away from fundamental limits. Specifically, $\eta$ rises with $ka$ (Fig. 2(a)), as expected for radiation from an electrically small radiator on the lossy FR4 substrate. The electrically-small Lebesgue_O3 bands radiate below 1% (0.08% at 1.15 *GHz*, $ka = 0.65$) whereas the bands approaching $ka \approx 2$ recover to 30-40% (40% at 3.73 *GHz* mode for Lebesgue_O2 and 34% at 4.40 *GHz* for Hilbert_O2). However, at matched $ka$, the $\eta$ for both the topologies merely scatter, with neither systematically more efficient. The Lebesgue patch exceeds Hilbert at $ka \approx 2.1$ (40% vs. 23%) but the trend reverses at $ka \approx 2.5$ (12% vs. 34%), so that across the full range neither topology is consistently the better radiator. Specifically, the $\eta$ parameter is governed by $ka$ and dielectric loss, and is independent of whether the current path is self-similar. A lossless control isolates this contribution, i.e., on a lossless substrate $(tan\delta = 0.0)$ the same Lebesgue patch recovers intrinsic peak gains of 3.4-6.8 *dBi* (Table S3), confirming that the observed low efficiency reflects dielectric loss rather than limited directivity [9].

The quality factor reinforces the observation. Every resonance of both curves lies well above the free-space McLean bound $Q \geq \frac{1}{(ka)^3} + \frac{1}{ka}$ [16] (Fig. 2(b)), and the margin widens with $ka$, from about 4 times the bound for the smallest electrical size (Hilbert_O2 1.05 *GHz* mode, $ka = 0.59$, $Q = 25.6$) to approximately 130 times the bound for the largest margin (Lebesgue_O3 4.76 *GHz* mode, $ka = 2.68$, $Q = 56.1$). The observed widening reflects the bound falling more steeply with $ka$ than the $Q$, which remains between 14 and 78 for the Lebesgue patch and 25 and 73 for the Hilbert patch. The findings identify the designed patches as conventional high-$Q$ patch resonances rather than limit-bound radiators, reinforced by the tighter patch-specific bound[11], narrowing the margin without changing the ranking. The trade-off underlying the null result (neither topology being systematically more efficient) is clearest in the most miniaturised bands, i.e., the sub-wavelength Lebesgue_O3 modes, spanning $ka = 0.65 - 1.07$, which reach the smallest electric sizes, but only at the highest $Q$ $(\approx 74 - 78)$, and the lowest $\eta$ $(< 3\%)$. The observation corroborates the penalty predicted from the Chu and Harrington bounds, respectively [8, 10]. The far-field patterns corroborate the observation. For both topologies, the peak gain tracks $ka$ rather than the curve, ranging from about 1.8 *dBi* at the largest bands down to -27 *dBi* for the sub-wavelength O3 modes (Table S1), and the low-directivity patterns remain broadly comparable between the two at matched electrical size (Fig. S3-S6). Overall, the two topologies prove interchangeable, i.e., where they resonate at comparable $ka$, their $Q$ values interleave with no systematic separation.

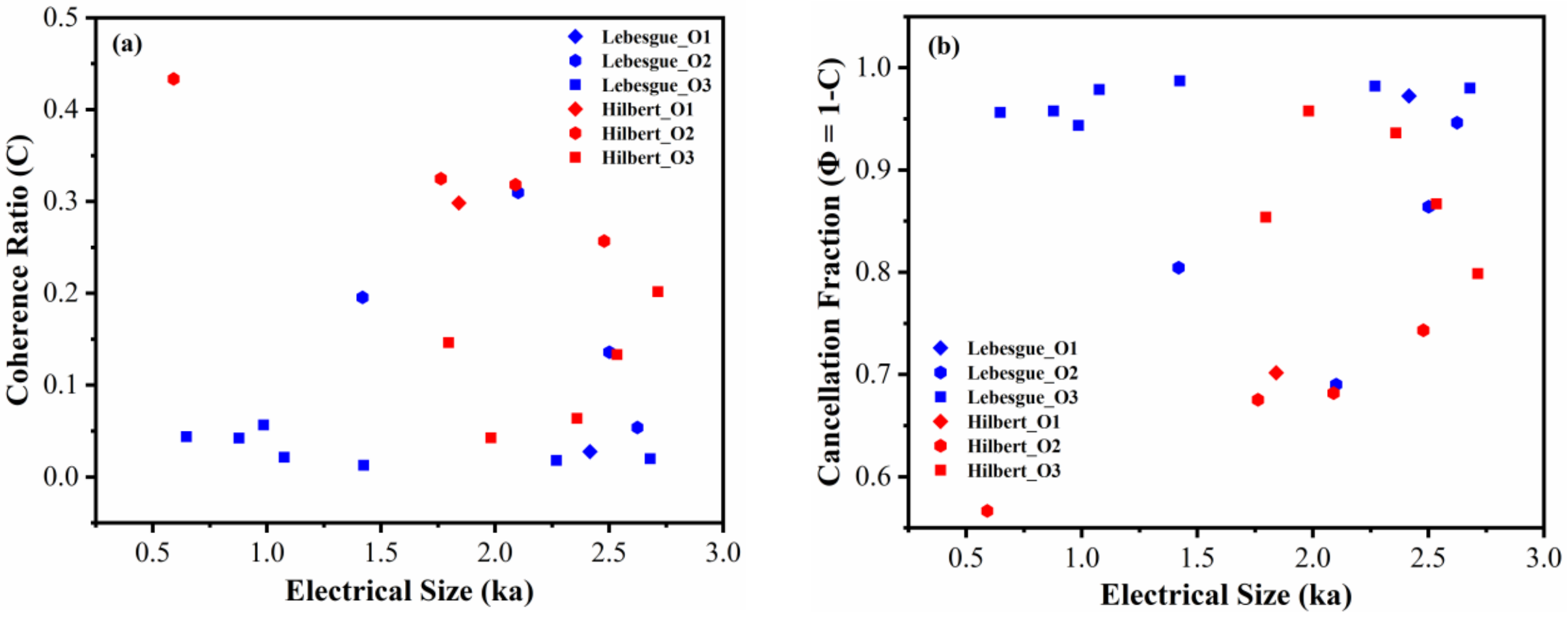

**Fig. 3** Variation of **(a)** current coherence ratio and **(b)** antiparallel-current cancellation fraction as a function of electrical size, respectively. Blue filled markers and red markers represent the Lebesgue and Hilbert patches, respectively.

The radiation efficiency and quality factor are observed to fail to differentiate between the two investigated fractal-like topologies. Subsequently, we studied the current distribution and observed it to be the characteristic where the topologies cease to be interchangeable. We introduced the coherence ratio $(C)$, defined as the magnitude of the net in-plane current normalised by the total unsigned current, for quantifying the current distribution. For the second-order of both topologies, the trend corroborates the null result, i.e., the matched bands near $ka \approx 2.1$ give $C = 0.31\ (\Phi = 0.69)$ (Fig. 3(a)), where $\Phi = 1 - \mathrm{C}$ is the current cancellation fraction, for the Lebesgue patch against $C = 0.32\ (\Phi = 0.68)$ for the Hilbert patch (Table S2). A meaningful separation appears only at O3, and in one direction. The Lebesgue construction drives the cancellation to saturation. Specifically, every one of its bands, from the sub-wavelength 1.15 *GHz* mode $(ka = 0.65)$ to the 4.76 *GHz* mode $(ka = 2.68)$, gives $\Phi$ between 0.94 and 0.99 (Fig. 3(b)), consequently, no more than 1% to 6% of the current as a net moment $(C = 0.013 - 0.056)$, independent of $ka$. Notably, the matched Hilbert_O3 curve never reaches this state; its cancellation is both weaker and scattered with $ka$ $(\Phi = 0.80 - 0.96, \mathrm{C} = 0.042 - 0.201)$, and recovers coherence at the highest band of 4.82 *GHz* with $\Phi = 0.80$. Thus, the near-total antiparallel self-cancellation at the O3 is specific to the Z-curve construction, where the current distribution carries an unambiguous topological signature.

Nonetheless, the signature is decoupled from the radiative performance. Across the saturated Lebesgue_O3, $\Phi$ barely varies, while $\eta$ spans more than two orders of magnitude, from 0.08% at 1.15 *GHz* to 10.78% at 4.76 *GHz* (Table S1), following $ka$ rather than $\Phi$. The antiparallel cancellation does not govern the efficiency; rather, the small-antenna bound. Thus, the defined metric is best read as a near-field descriptor of how the space-filling fold reorganises the current, rather than as a predictor of gain or efficiency. This explains why the topology can reshape the current distribution systematically at O3 while leaving the $\eta$ and $Q$ as a function of $ka$ envelopes of the two curves indistinguishable. The same contrast in the real space is shown by the surface current maps (Fig. S7-S8), where the Lebesgue_O3 patch is tiled by adjacent, oppositely directed arm currents. In contrast, the Hilbert patch sustains longer runs of co-directed flow.

Several constraints bound the scope of these results. A noticeable constraint is the feed-protocol asymmetry. The Lebesgue probe was parametrically optimised at each order to maximise the number of matched resonant bands, moving from -12.5 *mm* (O1) to -12.0 *mm* (O2) and -10.71 *mm* (O3), as shown in Fig. S9. The Hilbert probe was deliberately not optimised, where at each order it was held to the same order Lebesgue optimum. Because the Hilbert motif diverges from the Lebesgue motif beyond O1, at O3 the Lebesgue optimum falls in a gap; exact feed point matching is not possible by identical coordinates. Also, keeping the probe feed position constant with reference to the Lebesgue optimum isolates the curve topology as the only varied quantity. Nevertheless, it only affected the resonant bands and leaves the efficiency and quality factor comparison as a function of electrical size, and does not impede the central results. Two other caveats bound the mechanism. First, within each curve $\Phi$ also rises with $ka$, so the O3-separation is not cleanly disentangled from the associated increase in $ka$. Second, the controlled same-order, matched $ka$ comparison builds on few band pairs; thus, the signature, though directionally consistent, warrants confirmation under a feed-matched protocol. The study is also only simulation-based, and the results need experimental validation. Also, the efficiencies are computed with a PEC on a lossy FR4 substrate, capturing only dielectric loss; thus, characterized as upper bounds.

The reported study is a free-space characterization on an FR4 substrate, and the observed efficiencies highlight that the investigated space-filling curve patches are not competitive far-field radiators. Nevertheless, the fixed $38 \times 38\ mm^2$ aperture resonates at 12 frequencies for the Lebesgue_O1-O3 patch and 10 for the Hilbert_O1-O3 patch between 1 and 5 *GHz*. A dense multiband coverage is obtained on a single compact size, and since the shortfall in $\eta$ is governed by the substrate loss rather than by the patch topology or the radiation mechanism (Table S3), it is speculated that the same geometries on a low-loss substrate would retain the observed multiband behaviour while recovering the intrinsic directivity.

Regarding possible applicability, a compact multiband element whose distinguishing characteristic is in the near-field current distribution aligns with biomedical applications like microwave sensing rather than free-space communication. Particularly, in breast imaging and chronic disease monitoring systems, the antenna couples into high-permittivity, lossy tissue, where compactness, multiband coverage, and near-field behaviour have higher significance than free-space efficiency [20-22]. In this regard, fractal-like microstrip patch antennas, specifically, a concentric-ring fractal patch on FR4 covering 3-10.2 *GHz*, have reported detection of breast tumours at safe specific absorption rate levels on a breast phantom [23], while hybrid Minkowski-Peano-Koch patches on the same FR4 resonate across the Industrial, Scientific, and Medical (ISM) bands for biomedical application [4], including wearable textile realisations of fractal-like patches [24].

Microstrip resonators are also used as passive sensors through resonance frequency shifts from the dielectric contrast of the surrounding medium [25], for which a dense multiband spectrum provides simultaneous examination points. We present these as possible research directions, with each mentioned application requiring characterisation with a lower-loss substrate and with application-specific parameters. Nevertheless, since the topology confers no advantage for radiation efficiency, the choice of the curve would follow from the target bands, and not from a fractal-like space-filling curve superiority.

**Conclusion:** We studied and compared the non-FASS Lebesgue curve and FASS Hilbert curve microstrip patch topology at matched iteration order and electrical size. Both were observed to resonate above the McLean $Q$ bound and collapse onto a single radiation efficiency envelope governed by electrical size and dielectric loss, implying no miniaturization or efficiency advantage via relaxation of the self-similar property. The current-coherence metric was able to distinguish between the topologies at third-order and is a near-field descriptor of the space-filling curve-facilitated reorganization of current decoupled from gain and efficiency, and fixed by electrical size. The designed patches were observed to provide dense multiband coverage, holding promise for near-field sensing. This work shows that the curve's self-similar topology confers no radiative advantage; therefore, the choice of curve should follow from the target resonance bands for specific application.

**Supplementary Material:** The per-resonance reflection, impedance, far-field, surface current, and feed probe position data for the simulated space-filling curve patch antennas are provided in the supplementary material.

**Data Availability Statement:** All data supporting the findings of this study are embedded within the manuscript and its appendix file. The simulation codes are available from the corresponding author upon reasonable request.

**Declaration of competing interests:** The authors declare that they have no known competing financial interests or personal relationships that could have appeared to influence the work reported in this paper.

**Acknowledgement:** A. D. acknowledges the Indian Institute of Science (IISc) for providing the licensed version of MATLAB 2026b used for modeling and simulation in this work.

**Declaration of generative AI and AI-assisted technologies in the writing process:** Apart from using Grammarly and Claude Opus 4.8 for sentence structuring and formatting, no other AI or AI-assisted tools were utilized in the preparation of the manuscript or the study. After employing the tools, the authors have thoroughly reviewed and edited the content as necessary and take full responsibility for the publication’s content.

# Supplementary Material

# Near-field current cancellation signature of curve topology in space-filling patch antennas: A Lebesgue-Hilbert comparison

Tana John Tara[1,#], Abhijeet Das[2,#], Sanjeev Kumar[1,*]

[1]Center for Advanced Research, Department of Physics, Rajiv Gandhi University, Rono Hills, Doimukh, Arunachal Pradesh – 791112, India

[2]Department of Bioengineering, Indian Institute of Science, Bengaluru, Karnataka – 560012, India

[#]Equal contribution

[*]Corresponding Authors: sanjeev.kumar@rgu.ac.in

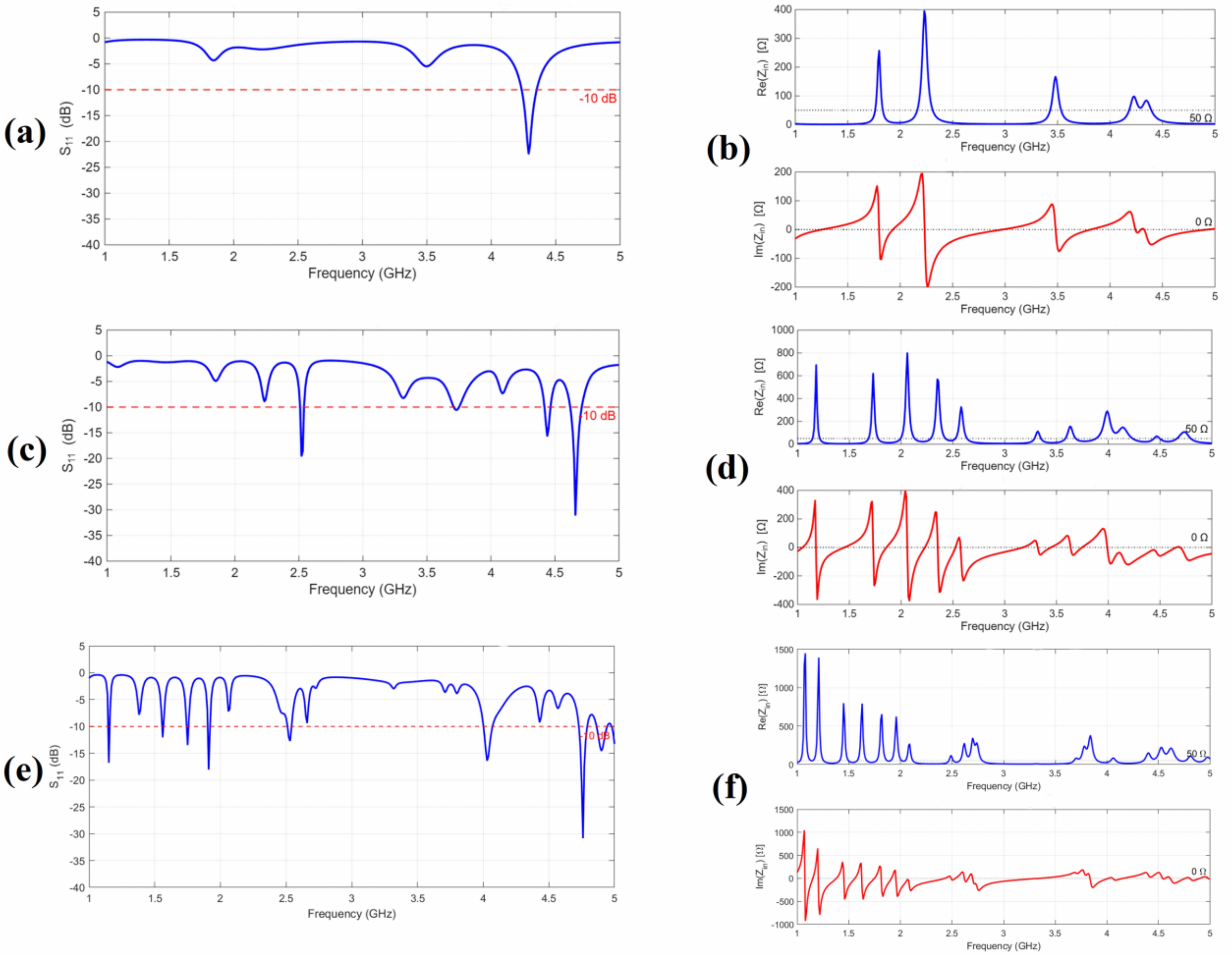

**Fig. S1** Per-band reflection coefficient $|S_{11}|$ (*dB*) and input impedance (**Ω**) versus frequency over 1-5 *GHz* for the Lebesgue patch $1^{st}$-order **(a-b)**, $2^{nd}$-order **(c-d)**, and $3^{rd}$-order **(e-f)**. Resonant bands are identified by $|S_{11}| < -10\ dB$.

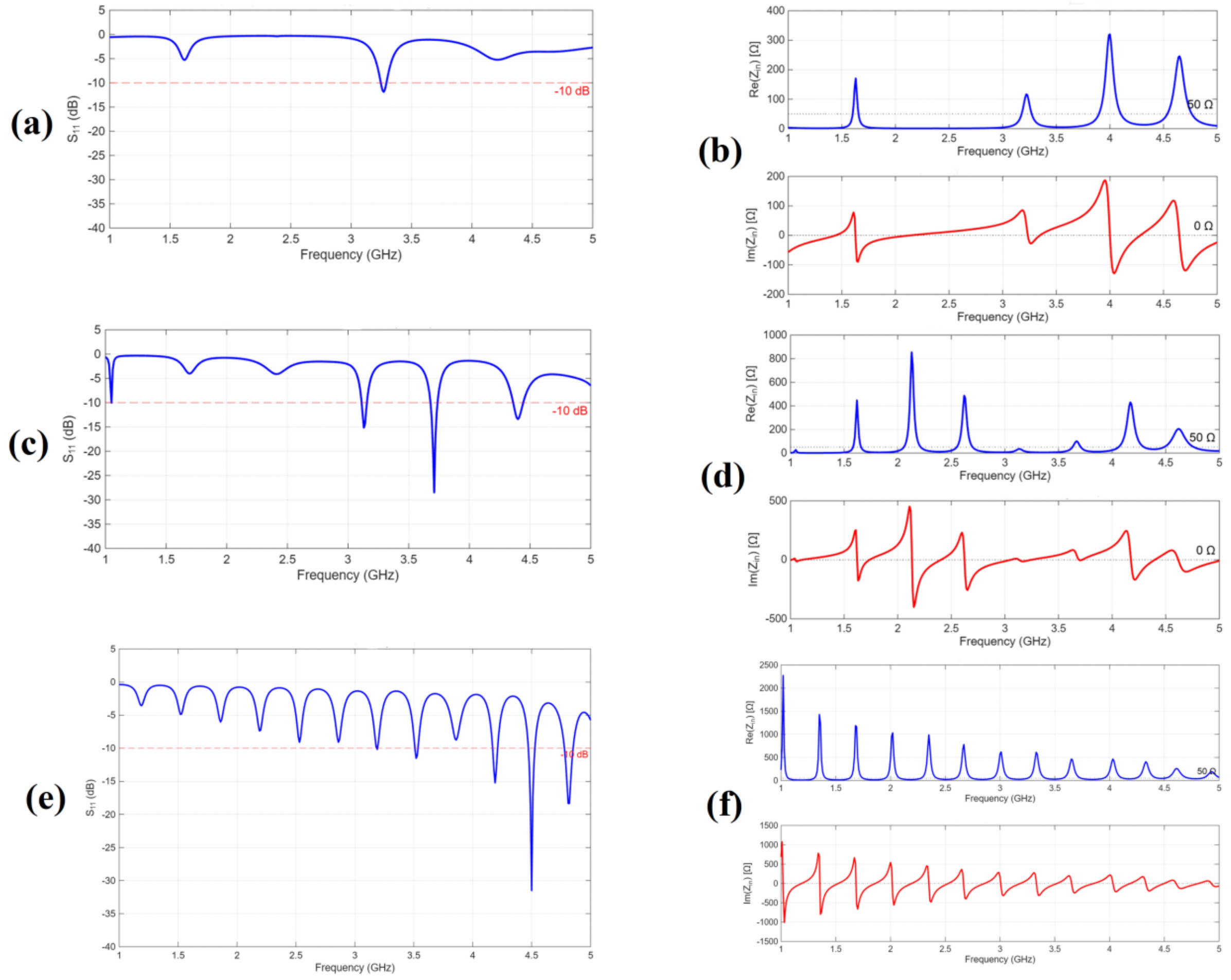

**Fig. S2** Per-band reflection coefficient $|S_{11}|$ ($dB$) and input impedance (Ω) versus frequency over 1-5 *GHz* for the Hilbert patch $1^{st}$-order **(a-b)**, $2^{nd}$-order **(c-d)**, and $3^{rd}$-order **(e-f)**. Resonant bands are identified by $|S_{11}| < -10\ dB$.

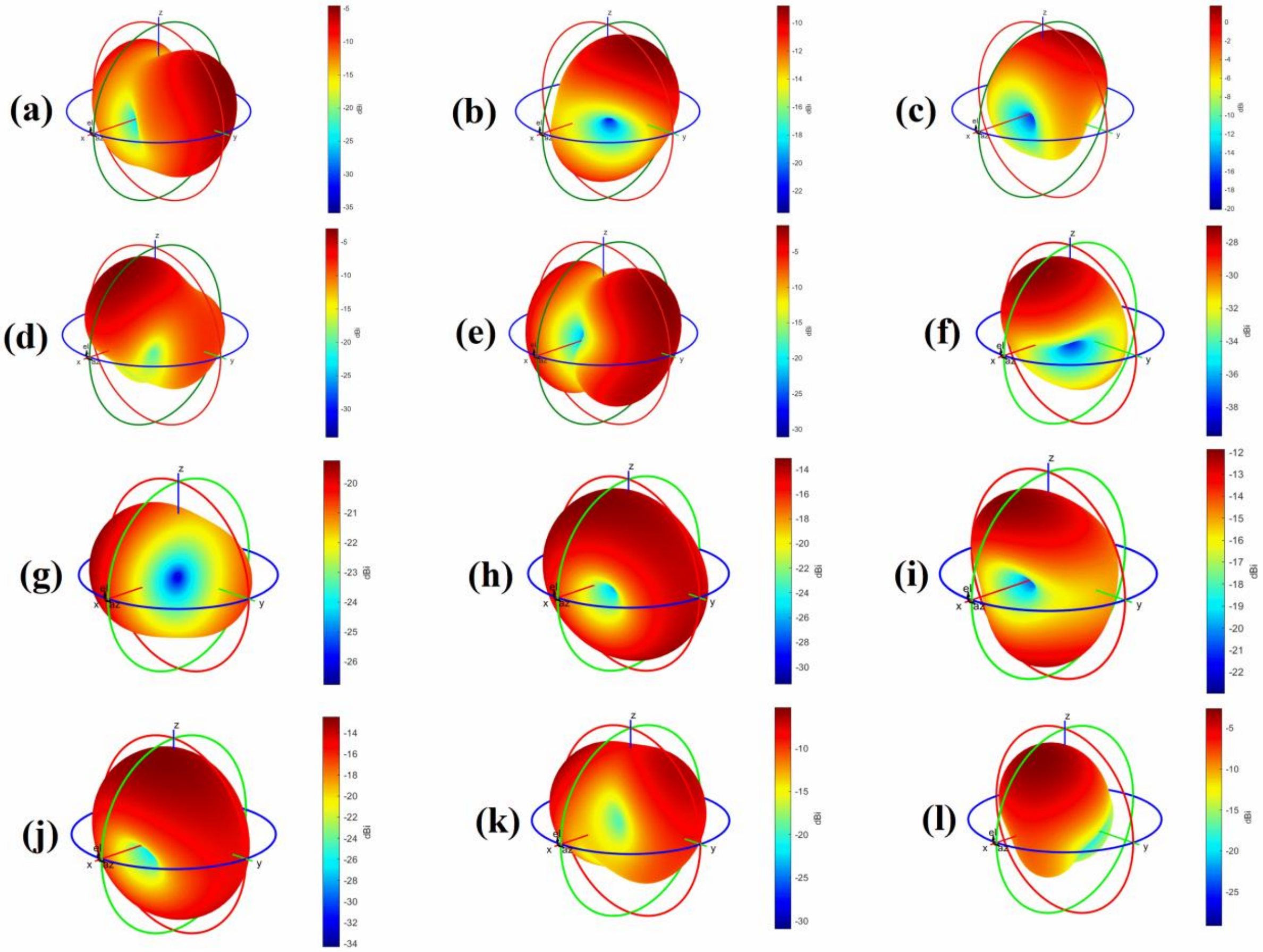

**Fig. S3** Three-dimensional realized gain radiation patterns of the Lebesgue patch at each resonant band: **(a)** $1^{st}$-order, 4.29 *GHz*, **(b-e)** $2^{nd}$-order, 2.52, 3.73, 4.44, and 4.66 *GHz*, and **(f-l)** $3^{rd}$-order, 1.15, 1.56, 1.75, 1.91, 2.53, 4.03, and 4.76 *GHz*. The colour scale highlights realized gain in decibels relative to isotropic (*dBi*), autoscaled independently for each panel.

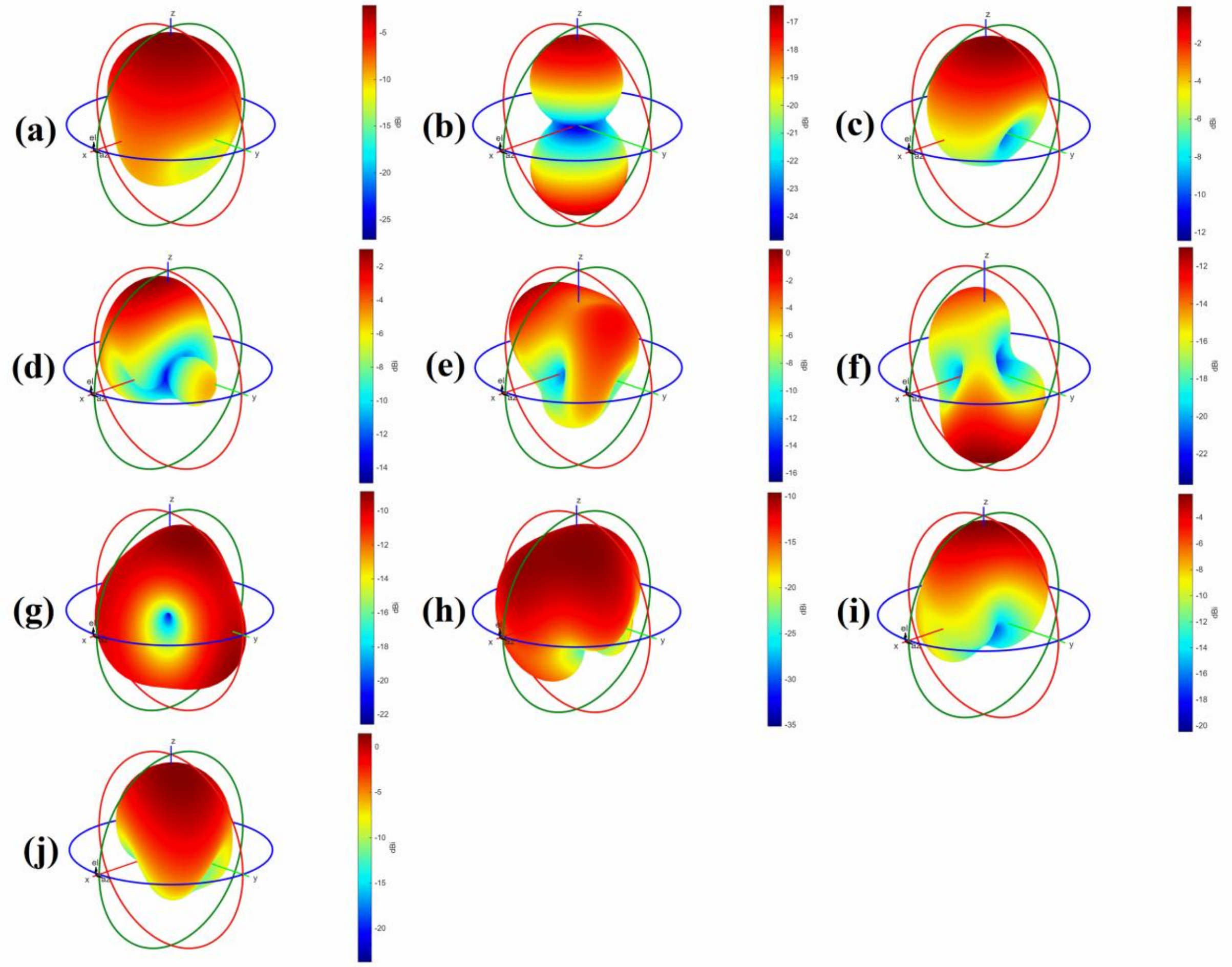

**Fig. S4** Three-dimensional realized gain radiation patterns of the Hilbert patch at each resonant band: **(a)** $1^{st}$-order, 3.27 *GHz*, **(b-e)** $2^{nd}$-order, 1.05, 3.13, 3.71, and 4.40 *GHz*, and **(f-j)** $3^{rd}$-order, 3.19, 3.52, 4.19, 4.50, and 4.82 *GHz*. The colour scale highlights realized gain in *dBi*, autoscaled independently for each panel.

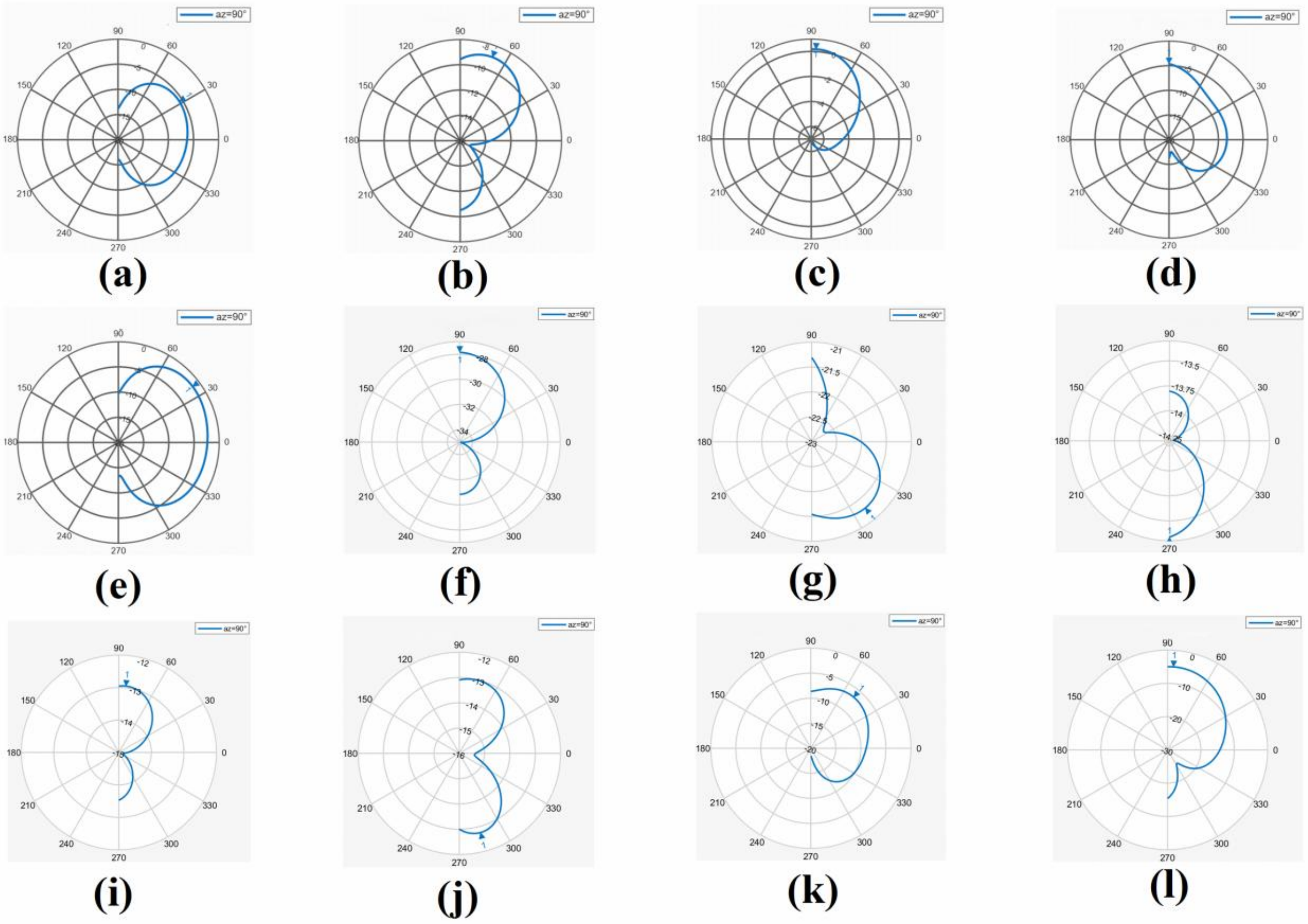

**Fig. S5** Two-dimensional principal-plane (E- and H-plane) gain cuts of the Lebesgue patch at each resonant band: **(a)** $1^{st}$-order, 4.29 *GHz*, **(b-e)** $2^{nd}$-order, 2.52, 3.73, 4.44, and 4.66 *GHz*, and **(f-l)** $3^{rd}$-order, 1.15, 1.56, 1.75, 1.91, 2.53, 4.03, and 4.76 *GHz*.

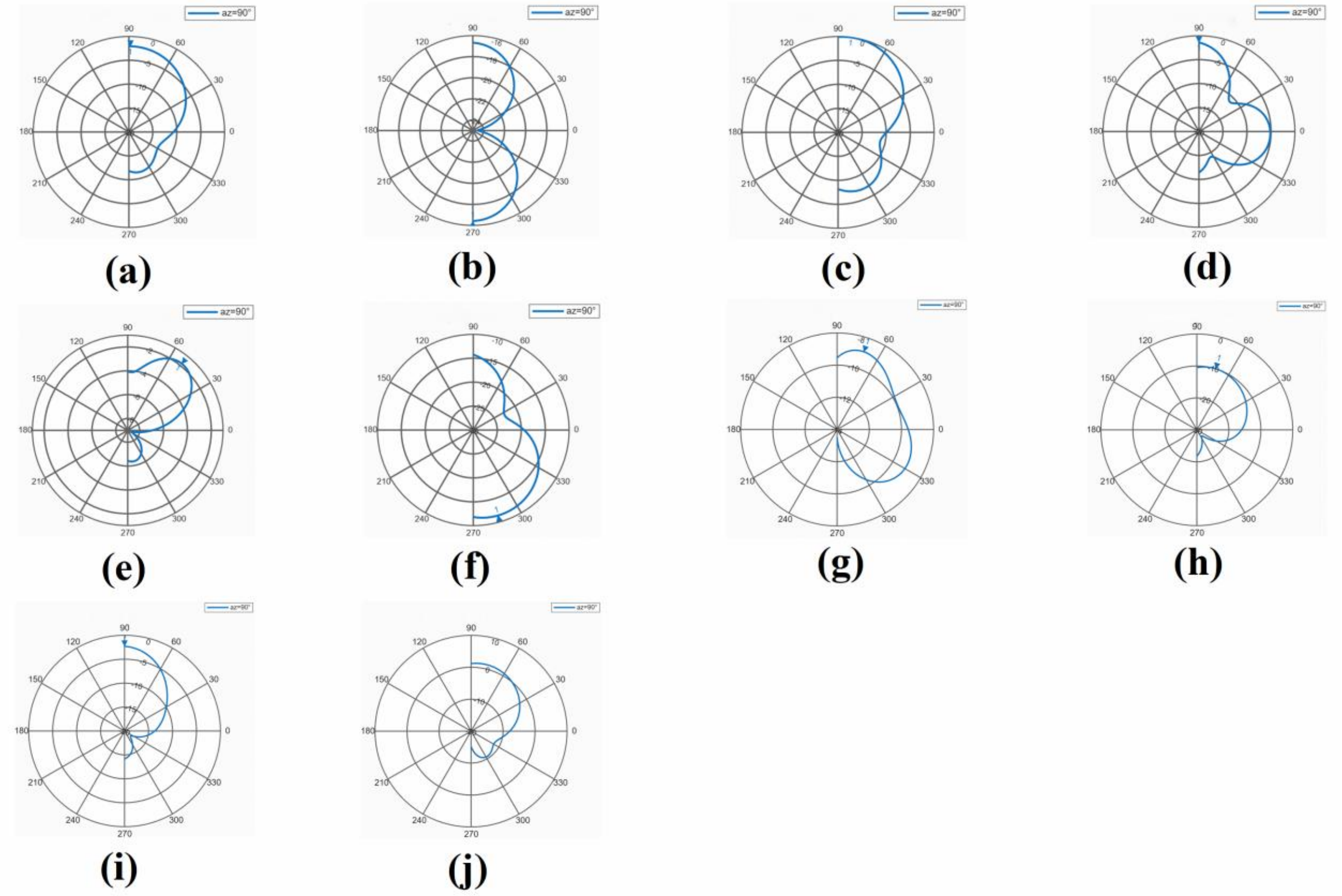

**Fig. S6** Two-dimensional principal-plane (E- and H-plane) gain cuts of the Hilbert patch at each resonant band: **(a)** $1^{st}$-order, 3.27 *GHz*, **(b-e)** $2^{nd}$-order, 1.05, 3.13, 3.71, and 4.40 *GHz*, and **(f-j)** $3^{rd}$-order, 3.19, 3.52, 4.19, 4.50, and 4.82 *GHz*.

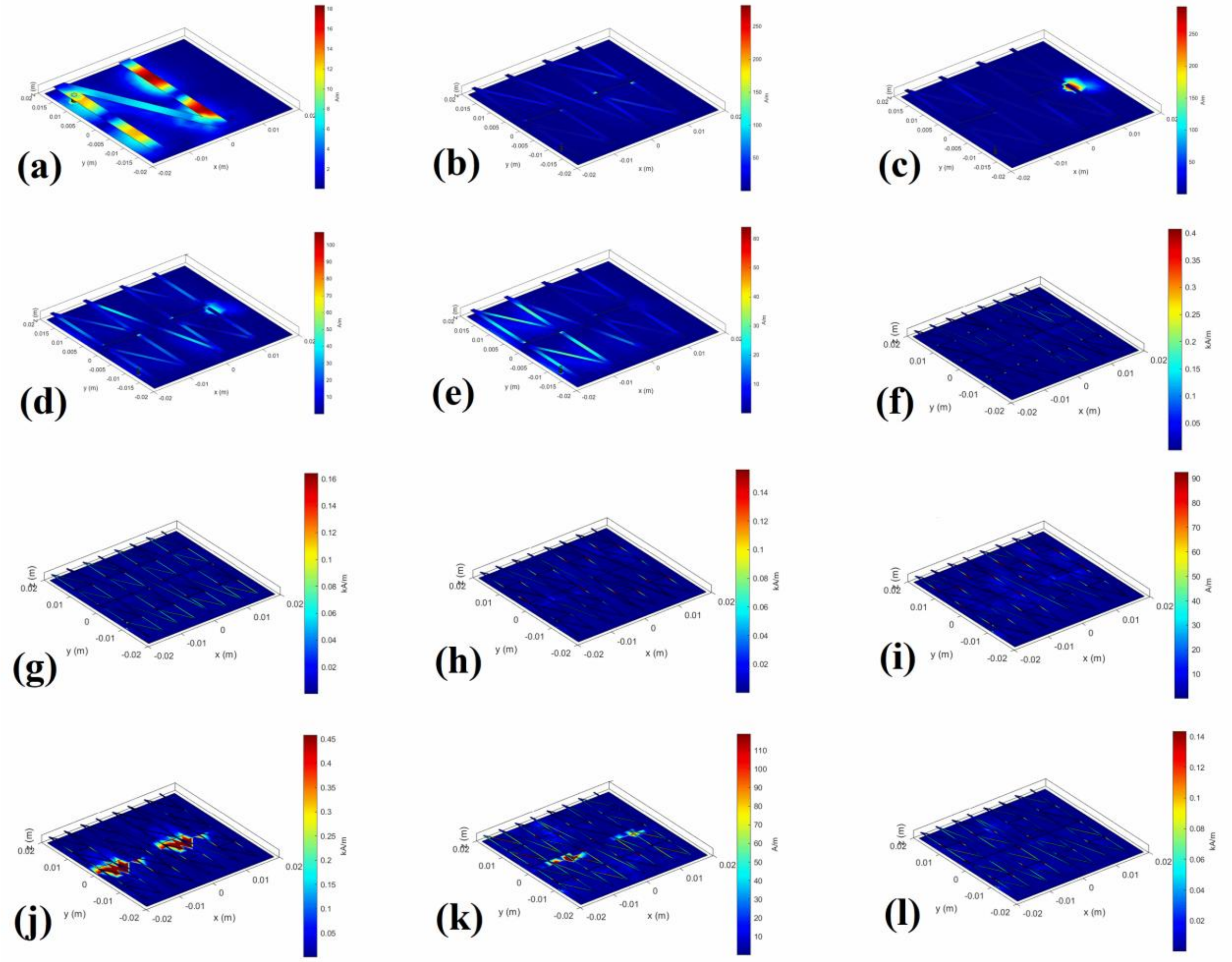

**Fig. S7** Surface-current distribution on the Lebesgue top conductor at each -10 *dB* resonance: **(a)** $1^{st}$-order, 4.29 *GHz*, **(b-e)** $2^{nd}$-order, 2.52, 3.73, 4.44, and 4.66 *GHz*, and **(f-l)** $3^{rd}$-order, 1.15, 1.56, 1.75, 1.91, 2.53, 4.03, and 4.76 *GHz*. The colour scale encodes the magnitude of surface current in Ampere per metre (*A/m*), autoscaled independently for each panel.

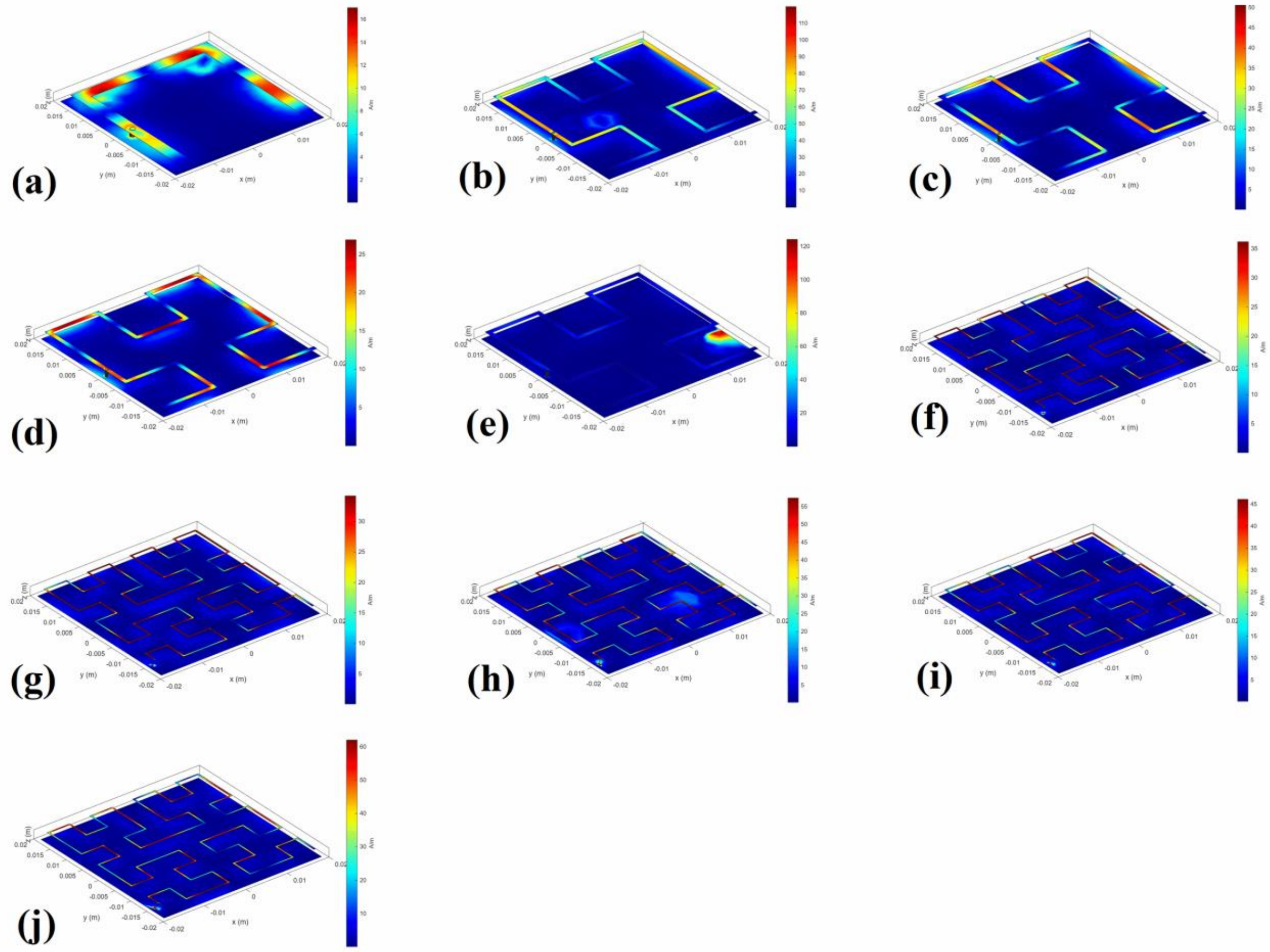

**Fig. S8** Surface-current distribution on the Hilbert top conductor at each -10 *dB* resonance: **(a)** $1^{st}$-order, 3.27 *GHz*, **(b-e)** $2^{nd}$-order, 1.05, 3.13, 3.71, and 4.40 *GHz*, and **(f-j)** $3^{rd}$-order, 3.19, 3.52, 4.19, 4.50, and 4.82 *GHz*. The colour scale encodes the magnitude of surface current in Ampere per metre (*A/m*), autoscaled independently for each panel.

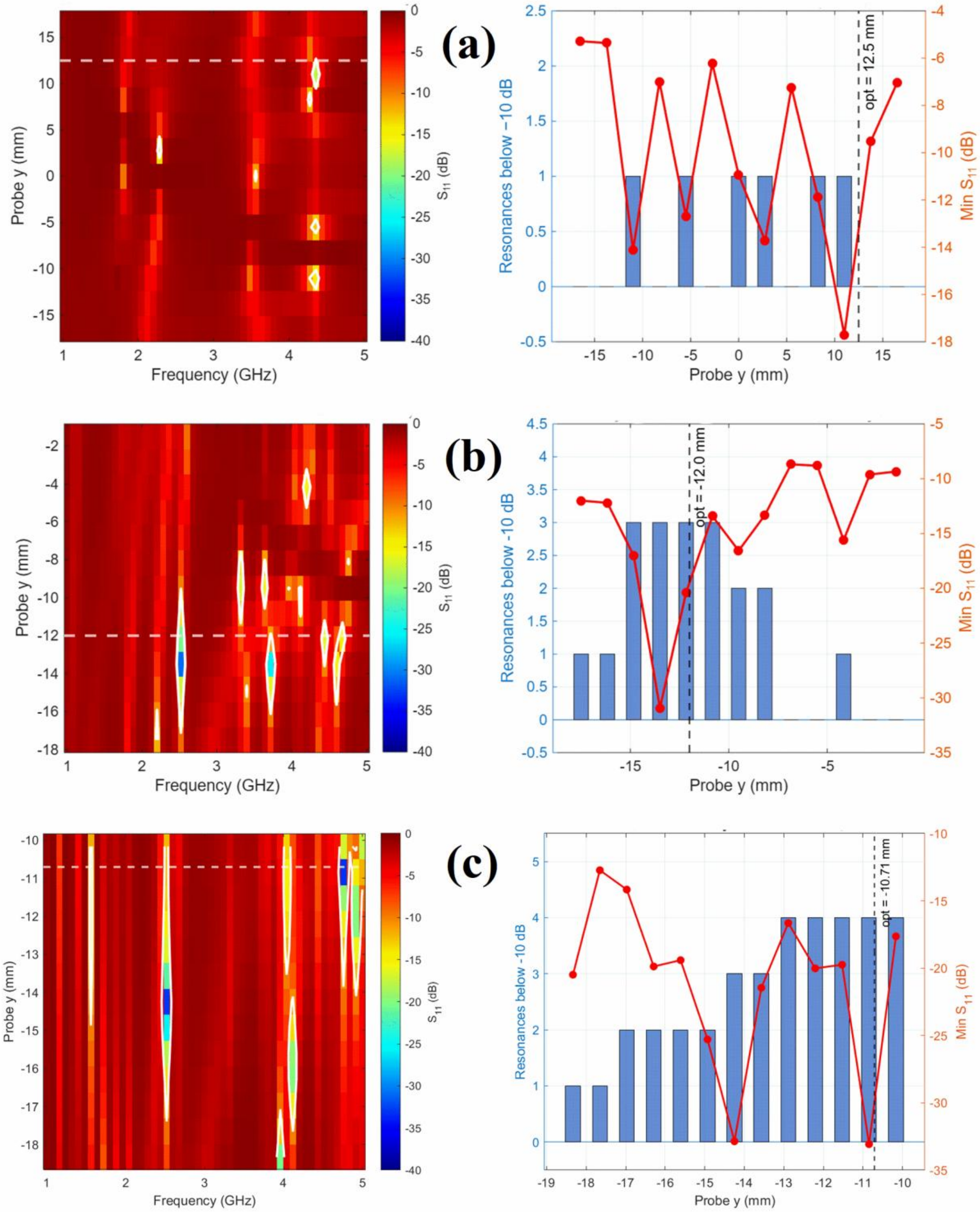

**Fig. S9** Optimization of coaxial-probe feed position as a function of **(a)** $1^{st}$-order, **(b)** $2^{nd}$-order, and **(c)** $3^{rd}$-order for the Lebesgue patch, from a two-stage parametric sweep.

| **Curve** | **Order** | **Resonant Frequency (*GHz*)** | **$S_{11}$ (dB)** | **Peak Gain (*dBi*)** | **Boresight (*dBi*)** | **Radiation Efficiency $\eta$ (%)** |
| --- | --- | --- | --- | --- | --- | --- |
| Lebesgue | 1 | 4.29 | -22.38 | -4.5 | -13.8 | 11.16 |
| | 2 | 2.52 | -19.52 | -8.8 | -9.6 | 5.71 |
| | 2 | 3.73 | -10.57 | 1.8 | 0.2 | 40.33 |
| | 2 | 4.44 | -15.62 | -2.9 | -4.6 | 11.76 |
| | 2 | 4.66 | -31.03 | -1.3 | -10.3 | 26.06 |
| | 3 | 1.15 | -16.77 | -27.0 | -27.8 | 0.08 |
| | 3 | 1.56 | -12.04 | -19.2 | -21.3 | 0.7 |
| | 3 | 1.75 | -13.48 | -13.1 | -13.8 | 2.99 |
| | 3 | 1.91 | -18.05 | -12.5 | -12.9 | 2.89 |
| | 3 | 2.53 | -12.72 | -11.9 | -13.1 | 3.15 |
| | 3 | 4.03 | -16.40 | -5.3 | -8.6 | 9.51 |
| | 3 | 4.76 | -30.82 | -2.7 | -5.01 | 10.78 |
| Hilbert | 1 | 3.27 | -11.89 | -2.1 | -2.1 | 16.52 |
| | 2 | 1.05 | -10.08 | -16.4 | -16.7 | 1.06 |
| | 2 | 3.13 | -15.19 | -0.05 | -0.1 | 32.56 |
| | 2 | 3.71 | -28.51 | -0.9 | -1.4 | 22.96 |
| | 2 | 4.40 | -13.40 | 0.3 | -4.03 | 34.2 |
| | 3 | 3.19 | -10.18 | -10.9 | -14.3 | 3.02 |
| | 3 | 3.52 | -11.54 | -8.8 | -9.5 | 5.87 |
| | 3 | 4.19 | -15.25 | -9.6 | -10.5 | 3.89 |
| | 3 | 4.50 | -31.54 | -2.2 | -2.3 | 15.8 |
| | 3 | 4.82 | -18.36 | 1.5 | 1.1 | 28.51 |

**Table S1.** Loss-enabled performance at each -10 dB resonant band from simulation on FR4 substrate and perfect electric conductor (PEC) patch. $S_{11}$ represents the reflection coefficient at resonance; peak gain and boresight ($\theta = 0º$) gain.

| **Curve** | **Order** | **Resonant Frequency ($GHz$)** | **Electrical Length ($ka$)** | **Coherence Ratio ($C$)** | **Cancellation Fraction ($\Phi$)** |
|---|---|---|---|---|---|
| Lebesgue | 1 | 4.29 | 2.41 | 0.028 | 0.97 |
| | 2 | 2.52 | 1.42 | 0.195 | 0.80 |
| | 2 | 3.73 | 2.10 | 0.31 | 0.69 |
| | 2 | 4.44 | 2.50 | 0.136 | 0.86 |
| | 2 | 4.66 | 2.62 | 0.054 | 0.95 |
| | 3 | 1.15 | 0.65 | 0.044 | 0.96 |
| | 3 | 1.56 | 0.88 | 0.042 | 0.96 |
| | 3 | 1.75 | 0.98 | 0.056 | 0.94 |
| | 3 | 1.91 | 1.07 | 0.021 | 0.98 |
| | 3 | 2.53 | 1.42 | 0.013 | 0.99 |
| | 3 | 4.03 | 2.27 | 0.018 | 0.98 |
| | 3 | 4.76 | 2.68 | 0.02 | 0.98 |
| Hilbert | 1 | 3.27 | 1.84 | 0.30 | 0.70 |
| | 2 | 1.05 | 0.59 | 0.433 | 0.57 |
| | 2 | 3.13 | 1.76 | 0.325 | 0.67 |
| | 2 | 3.71 | 2.09 | 0.318 | 0.68 |
| | 2 | 4.40 | 2.48 | 0.257 | 0.74 |
| | 3 | 3.19 | 1.80 | 0.146 | 0.85 |
| | 3 | 3.52 | 1.98 | 0.042 | 0.96 |
| | 3 | 4.19 | 2.36 | 0.064 | 0.94 |
| | 3 | 4.50 | 2.53 | 0.133 | 0.87 |
| | 3 | 4.82 | 2.71 | 0.201 | 0.80 |

**Table S2.** Antiparallel-current cancellation metrics for the Lebesgue and Hilbert space-filling curve-shaped patches for $1^{st}$- to $3^{rd}$-order, respectively.

| **Curve** | **Order** | **Resonant Frequency (*GHz*)** | **$S_{11}$ (*dB*)** | **Peak Gain (*dBi*)** | **Boresight (*dBi*)** |
| --- | --- | --- | --- | --- | --- |
| Lebesgue | 1 | 4.35 | -9.39 | 4.6 | -12.03 |
| | 2 | 3.64 | -17 | 4.3 | -5.9 |
| | 2 | 4.04 | -11 | 4.9 | 4.8 |
| | 3 | 3.32 | -13 | 3.4 | 2.4 |
| | 3 | 4.56 | -12 | 6.8 | 6.4 |

**Table S3.** Lossless performance of the Lebesgue patch, computed with a PEC patch, ground, and a lossless substrate. The peak and boresight gains represent the intrinsic, loss-free directivity. The radiation efficiency is 100% by construction.